\documentclass[11pt]{article}
\usepackage{amsmath}
\usepackage{graphicx}
\usepackage{comment}
\usepackage{xcolor}
\usepackage{hyperref}
\hypersetup{
colorlinks=true, 
colorlinks = true,
linkcolor = blue,
urlcolor = blue,
citecolor = blue,
anchorcolor = blue}
\usepackage{booktabs}
\usepackage{siunitx}

\usepackage{orcidlink}
\usepackage{amssymb}
\usepackage{authblk}
\usepackage{subcaption}
\usepackage[symbol]{footmisc}
\usepackage{float}

\usepackage[
  left=2cm,
  right=2cm,
  top=2.5cm,
  bottom=2.5cm
]{geometry}

\usepackage{lineno}

\title{Simulation of atmospheric muons using the \texttt{Daemonflux} model in the KM3NeT experiment and comparison to data\\[0.5cm]
\Large The KM3NeT Collaboration\thanks{Corresponding Author: km3net-pc@km3net.de} }

\author[b,a]{O.~Adriani\,\orcidlink{0000-0002-3592-0654}}
\author[c,bi]{A.~Albert}
\author[d]{A.\,R.~Alhebsi\,\orcidlink{0009-0002-7320-7638}}
\author[d]{S.~Alshalloudi\,\orcidlink{0009-0000-6757-7224}}
\author[e]{F.~Ameli}
\author[f]{F.~Andersen\,\orcidlink{0009-0005-2153-3337}}
\author[g]{M.~Andre}
\author[h]{L.~Aphecetche\,\orcidlink{0000-0001-7662-3878}}
\author[i]{M. Ardid\,\orcidlink{0000-0002-3199-594X}}
\author[i]{S. Ardid\,\orcidlink{0000-0003-4821-6655}}
% ...
\affil[a]{Universit{\`a} di Firenze, Dipartimento di Fisica e Astronomia, via Sansone 1, Sesto Fiorentino, 50019 Italy}
\affil[b]{INFN, Sezione di Firenze, via Sansone 1, Sesto Fiorentino, 50019 Italy}
\affil[c]{Universit{\'e}~de~Strasbourg,~CNRS,~IPHC~UMR~7178,~F-67000~Strasbourg,~France}
\affil[d]{Khalifa University of Science and Technology, Department of Physics, PO Box 127788, Abu Dhabi,   United Arab Emirates}
\affil[e]{INFN, Sezione di Roma, Piazzale Aldo Moro, 2 - c/o Dipartimento di Fisica, Edificio, G.Marconi, Roma, 00185 Italy}
\affil[f]{IFIC - Instituto de F{\'\i}sica Corpuscular (CSIC - Universitat de Val{\`e}ncia), c/Catedr{\'a}tico Jos{\'e} Beltr{\'a}n, 2, 46980 Paterna, Valencia, Spain}
\affil[g]{Universitat Polit{\`e}cnica de Catalunya, Laboratori d'Aplicacions Bioac{\'u}stiques, Centre Tecnol{\`o}gic de Vilanova i la Geltr{\'u}, Avda. Rambla Exposici{\'o}, s/n, Vilanova i la Geltr{\'u}, 08800 Spain}
\affil[h]{Subatech, IMT Atlantique, IN2P3-CNRS, Nantes Universit{\'e}, 4 rue Alfred Kastler - La Chantrerie, Nantes, BP 20722 44307 France}
\affil[i]{Universitat Polit{\`e}cnica de Val{\`e}ncia, Instituto de Investigaci{\'o}n para la Gesti{\'o}n Integrada de las Zonas Costeras, C/ Paranimf, 1, Gandia, 46730 Spain}
% ...
\affil[bi]{Universit{\'e} de Haute Alsace, rue des Fr{\`e}res Lumi{\`e}re, 68093 Mulhouse Cedex, France}
% ...

\date{}

\begin{document}

\maketitle
\newpage
\begin{abstract}
In this article, a novel parameterisation is introduced within the atmospheric muon bundle generator \texttt{MUPAGE}, which describes the flux and energy distribution of single muons and multiple-muon bundles expected in the deep-sea KM3NeT neutrino detectors. The simulation of atmospheric muons is closely connected to an unresolved issue in the field of cosmic-ray physics, known as the Muon Puzzle, whereby atmospheric muon data are systemically underestimated by simulations, as reported by multiple cosmic-ray experiments worldwide. The hadronic interaction models, used in detailed cosmic-ray air shower simulations such as \texttt{CORSIKA}, are a potential source of this discrepancy. The KM3NeT collaboration has also reported a higher atmospheric muon event rate compared to predictions by state-of-the-art cosmic-ray flux and hadronic interaction models.
A novel, data-driven atmospheric lepton flux model \texttt{Daemonflux} has recently been shown to address this discrepancy with respect to the KM3NeT data. The means through which \texttt{Daemonflux} is included in the simulation of atmospheric muons in KM3NeT is discussed in this article, and the validation of this new simulation is performed through comparison with data. Using the method described in this article, the difference between the KM3NeT data and the simulations falls below 10\%, and the systematic uncertainties arising from the atmospheric muon flux are significantly reduced.
\end{abstract}

\section{Introduction}

\label{intro}
The extensive air showers, produced by cosmic rays (CRs) interacting with the Earth's atmosphere, result in a large number of secondary particles which include muons. Some of these atmospheric muons can reach the sea level with TeV-scale energies and above~\cite{andreypaper}; they may arrive as individual muons or as a muon `bundle', a group of quasi-parallel muons created from the same interaction. They traverse the seawater to depths of a few kilometres~\cite{lepflux,Gaisser}, and form the main contribution to the event rates in the KM3NeT detectors. With two detectors at different depths and locations, the KM3NeT research infrastructure can probe a wide energy range of the atmospheric muon flux and contribute to cosmic-ray physics, alongside its primary goals of determining the neutrino mass ordering  and carrying out neutrino astronomy~\cite{km3netloi}. 

A widely reported and yet-unresolved issue in the field of high-energy physics is the `Muon Puzzle'~\cite{muonpuzzle}, where cosmic ray air shower simulations, which include state-of-the-art hadronic interaction models (HIMs), show a significant muon deficit with respect to measurements from cosmic-ray experiments across the globe. Although promising studies have emerged in recent years, the discrepancy has not been fully addressed across the entire primary cosmic ray energy range~\cite{eposlhcr,sibyll}. Simulations of atmospheric muon rates in the KM3NeT detectors have shown underestimations of the data ranging from $\sim$40\% to $\sim$70\%~\cite{andreypaper}. In that study, the parameterisation of the atmospheric muon bundle generator \texttt{MUPAGE}~\cite{mupage1,mupage2} was tuned to a detailed cosmic ray air shower simulation using \texttt{CORSIKA}~\cite{corsika}, which employs the Global Spline Fit (GSF) model to describe the primary cosmic ray flux and mass composition~\cite{gsf}. The high-energy hadronic interactions were simulated using the Sibyll 2.3d model~\cite{sibyll}.

\texttt{MUPAGE} allows for a fast generation of single muons and multi-muon bundles in the KM3NeT detectors, through the use of parametric formulae. Tuning these parameters to \texttt{CORSIKA} simulations gives a computationally efficient reproduction of detailed and physically-motived simulations using the latest cosmic ray flux models and HIMs. \texttt{MUPAGE} was tuned on the data collected by the MACRO undergorund detector~\cite{macro} and primarily developed for usage by the ANTARES collaboration~\cite{antares}, and has subsequently been adopted and updated for the KM3NeT experiment. In \texttt{MUPAGE}, the muons in the bundles are generated on the plane perpendicular to the shower axis and then their vertices are propagated forward or backward following the bundle direction, in order to reach the surface of the cylindrical volume of the detector. Recently, an energy correction was added in order to account for this propagation, according to the parameterisation in Ref.~\cite{Bugaev}. Other updates by the KM3NeT collaboration include the following improvements for the handling and efficiency of the software: the parameters of the formulae can be provided externally without a need for recompilation; an option has been added to order muon bundle events according to the generation time; an option was introduced to assign a weight to each event instead of hit and miss sampling for the energy, which alleviates the computational cost. A new public release of the \texttt{MUPAGE} software accompanies this paper \cite{MUPAGERelease}.

A new, promising means of improving the muon simulation in KM3NeT is through the atmospheric lepton flux model named \texttt{Daemonflux}~\cite{daemonflux}. It uses a data-driven model, \texttt{DDM}, to describe the hadronic interactions~\cite{ddm}. \texttt{DDM} is composed of a collection of fits to a set of inclusive particle production cross section measurements from fixed-target experiments. The GSF model is used to describe the primary CR flux and its mass composition since it is data-driven and the most precise model to date. However, the number of parameters in GSF (about $90$) is reduced following a principal component analysis, resulting in six parameters which are used to describe the primary cosmic ray flux and its uncertainties. \texttt{MCEq}~\cite{mceq} is a cascade equation solver, used to evaluate sea level fluxes of atmospheric leptons as predicted by various models such as Sibyll 2.3d. The combination of GSF+\texttt{DDM}, also incorporated in \texttt{MCEq}, is then calibrated to sea-level muon data, resulting in the \texttt{Daemonflux} model for atmospheric lepton fluxes. Uncertainties on the flux provided by the model are derived from data and are the lowest to date.

In this article, the incorporation of \texttt{Daemonflux} into the \texttt{MUPAGE} parameterisation is described, taking advantage of the parametric tuning procedure described in Ref.~\cite{andreypaper}. The resulting simulation is then compared to reconstructed muons in the KM3NeT data. 

In Sect.~\ref{sec:km3net}, the KM3NeT neutrino experiment is described. The implementation of the \texttt{Daemonflux} model in the \texttt{MUPAGE} atmospheric muon bundle generator is detailed and the tuning procedure validated in Sect.~\ref{sec:tuning}. In Sect.~\ref{sec:EvtSel}, an event selection is introduced and the systematic uncertainties associated with KM3NeT data are described and evaluated. In Sect.~\ref{sec:datamc}, the atmospheric muon data are compared to the new simulation. The study is summarised in Sect.~\ref{sec:conclusion}.

\section{The KM3NeT Experiment}
\label{sec:km3net}
The KM3NeT neutrino research infrastructure comprises two detectors currently under construction at separate sites on the Mediterranean Sea floor. With the  KM3NeT/ARCA detector, the collaboration aims to study astrophysical sources of neutrinos and probe astrophysical neutrino fluxes, whilst the 
KM3NeT/ORCA detector is designed to measure neutrino oscillation parameters to a high degree of precision, and to determine the yet-unknown neutrino mass ordering~\cite{km3netloi}. ARCA is located about 100~km offshore Portopalo di Capo Passero in Sicily, Italy, anchored at a depth of approximately 3500~m below sea level. The ORCA detector is located about 40~km offshore Toulon in France, at a depth of approximately 2450~m.

Relativistic charged particles, such as atmospheric 
muons created in extensive air showers, or those produced in neutrino interactions with the seawater, induce Cherenkov photons which can be detected by an array of photomultiplier tubes (PMTs). In the KM3NeT detectors, thirty-one PMTs of $\sim$3~inch diameter are enclosed in pressure-resistant glass spheres of diameter $\sim$0.44~m each, arranged in order to provide 4$\pi$ directional coverage. These glass spheres also contain power, processing, and read-out electronics, which together with the PMTs and an acoustic piezoelectric sensor form a digital optical module (DOM)~\cite{dompaper}. A detection unit (DU) of the infrastructure is composed of 18 DOMs arranged between two Dyneema\textsuperscript{\textregistered} ropes at repeating distances, like the rungs of a ladder. 

The DUs are attached to a sea-floor network of electronic and optical cables for the transmission of data, communication with the electronics, and for real-time monitoring of the detector components and environment. They are anchored to the sea floor, and arranged vertically  through their own buoyancy and the aid of additional buoys. In ARCA, the inter-DOM and inter-DU distances are about 36~m and 90~m, respectively. In ORCA, the respective inter-DOM and inter-DU distances are approximately 9~m and 20~m. The larger, more sparsely instrumented volume of seawater in ARCA allows for the probing of higher neutrino energies ($\mathcal{O}(100 \text{ GeV})$ - $\mathcal{O}(100 \text{ PeV})$), compared to the more dense instrumentation of ORCA, which probes neutrino interactions at lower energies with high precision (GeV energies). The envisaged complete detectors consist of $\sim$100 DUs for ORCA and $\sim$200 DUs for ARCA, instrumenting 7~Mton and 1~Gton of seawater, respectively.

Both detectors are currently under construction, with a phased deployment of the DUs. However, the KM3NeT collaboration is already reporting competitive physics results from both detectors with the data taken thus far, e.g. Refs.~\cite{orca6oscillations,vheevent}. In this study, the number of DUs `$X$' are denoted as
ORCA$X$ and ARCA$X$. 

 The detectors take data in defined time periods (typically three hours) referred to as runs. Each run is calibrated, with the timing information synchronised to nanosecond accuracy between all detector components, and the DOM positions and orientations determined in quasi-real time through a global fit of acoustic data~\cite{dynamiccalibration}. The data are triggered upon, where physics events are filtered from the data and separated from the potential background~\cite{evtfilter}. The nanosecond-level timing resolution and a precise position calibration of 20~cm accuracy and PMT efficiency calibration are essential for reconstructing muon tracks, predominantly produced by charged current muon neutrino interactions and cosmic ray interactions in the Earth's atmosphere, as well as electromagnetic and hadronic showers resulting from all other neutrino interaction channels. Event reconstruction is carried out with dedicated track or shower reconstruction algorithms~\cite{me}.

 Monte Carlo (MC) simulations of the aforementioned atmospheric muons are performed at the surface of a virtual cylinder named the can, which surrounds each KM3NeT detector with height and radius corresponding to those of the instrumented volume, enlarged to account for the events that originate outside the instrumented volume and may induce a signal in the detector. In the case of \texttt{MUPAGE}, muon bundles are generated on the surface of the can according to its parametric fluxes. For \texttt{CORSIKA}, atmospheric muon bundles are simulated in extensive air showers and then propagated from sea level to the can. In both cases, the generated events in the detector are processed through a dedicated KM3NeT software which simulates the propagation of the induced Cherenkov light and the PMT response, using data tables which describe the number of expected photoelectrons as a function of the arrival time of light on the PMT~\cite{pdfs}. The simulated events are processed with the same trigger algorithm used for real data and are reconstructed. 

\section{Inclusion of \texttt{Daemonflux} in the simulations of atmospheric muons in KM3NeT}
\label{sec:tuning}
In order to implement \texttt{Daemonflux} in the simulation chain used by KM3NeT, it is important to note that the model provides the muon flux at sea level at a given energy, agnostic to the multiplicity (i.e. number of muons) of the bundle. This information should then be propagated to the single muons and multi-muon bundles.
This implementation is described in detail below.

\texttt{CORSIKA}, employing the GSF and Sibyll 2.3d models, is used in KM3NeT to simulate muon bundles at the surface and depths below sea level. \texttt{Daemonflux} is encapsulated in the form of event weights, which are applied to \texttt{CORSIKA} events. The internal MUPAGE parameters are then tuned to match these re-weighted \texttt{CORSIKA} simulations.

\subsection{Correction Factors} 
In order to re-weight \texttt{CORSIKA} events according to \texttt{Daemonflux}, the ratio between the muon fluxes from  \texttt{Daemonflux} and GSF+Sibyll is evaluated as a function of the energy and zenith angle of the muons at sea level using the \texttt{MCEq} code. 
Sibyll~2.3c is the most recent version available publicly in the \texttt{MCEq} software at the time of analysis; the difference between the 2.3c and 2.3d versions is expected to be negligible compared to the experimental uncertainties on the muon rates in KM3NeT. The calculations are performed assuming the US Standard atmospheric profile~\cite{USStdAtmo}.

\begin{figure}[!ht]
\centering
\includegraphics[width=0.495\textwidth]{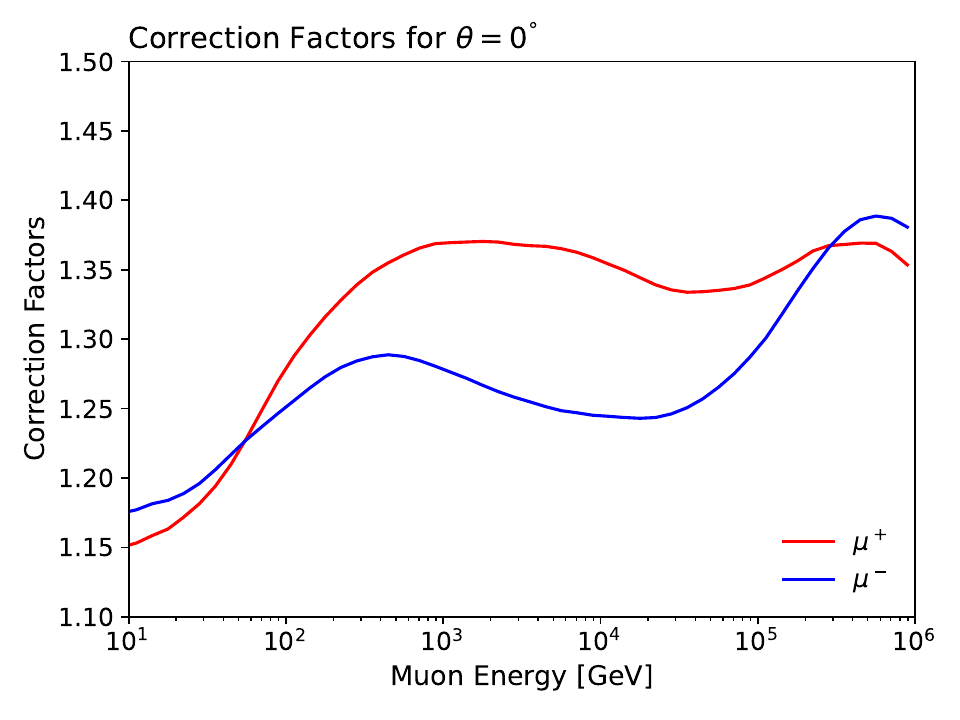}
\includegraphics[width=0.495\textwidth]{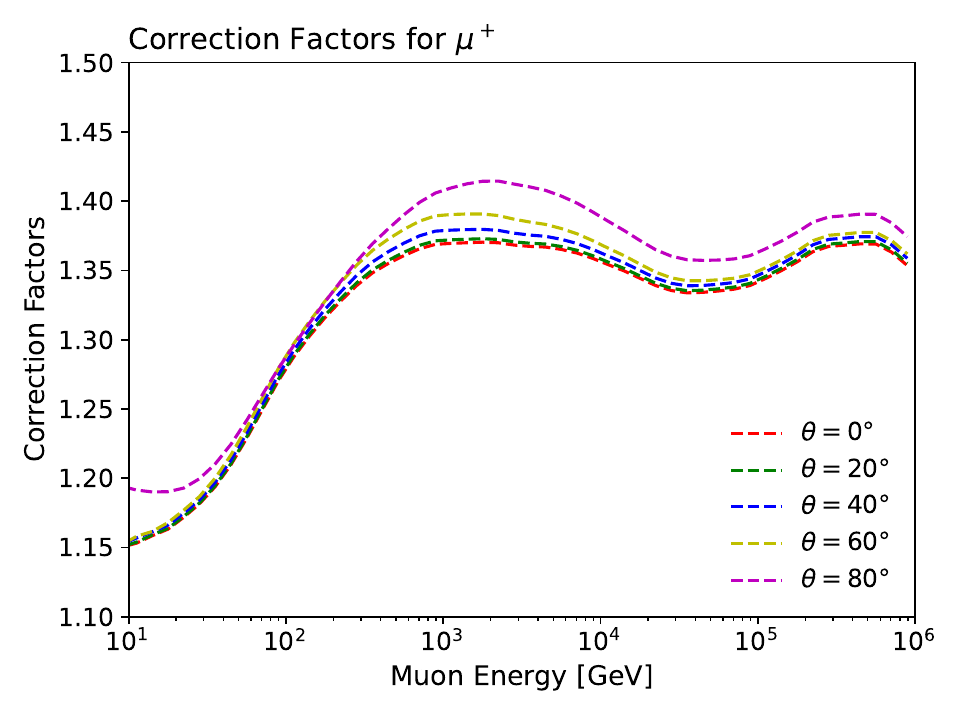}
\caption{\label{CF}Top: The Correction Factors, defined in Eq.~\ref{eq:CF}, for vertical~($\theta = 0^\circ$) $\mu^+$ and $\mu^-$ are compared as a function of the muon energy. Bottom: The Correction Factors for $\mu^+$ are shown as a function of the muon energy for several zenith angles (in $\deg$).}
\end{figure}

The ratio between the muon fluxes from the two models is different for $\mu^+$ and $\mu^-$ (see Fig.~\ref{CF}) and is implemented as two separate sets of `Correction Factors' (CFs).
These CFs are defined as
	\begin{equation}
	\text{CF}(E,\theta) = \frac{\Phi_{\text{\texttt{Daemonflux}}}(E,\theta)}{\Phi_{\text{GSF+Sibyll 2.3c}}(E,\theta)} \, .
    \label{eq:CF}
	\end{equation} 
The resulting CFs as a function of the muon energy for selected values of the zenith angle are also shown in Fig.~\ref{CF}. 
The CFs are evaluated in 71 bins of energy and for each degree of the zenith angle.
They are applied as event weights in \texttt{CORSIKA} simulations, using the charge, energy, and zenith angle of the leading muon (i.e. that with the highest energy) at sea level in each muon bundle. The choice of re-weighting the \texttt{CORSIKA} events using the leading  muon is not unique. Other alternatives such as using the total bundle energy and the weighted average of the energy for each muon bundle have also been tested. The resulting impact on the muon rate as a function of the zenith angle and energy is found to be negligible. 

The \texttt{Daemonflux} model provides data-driven uncertainties on the overall muon flux, taking into account the correlations between the parameters of the model. These uncertainties are propagated to \texttt{CORSIKA} events using two additional sets of CFs, defined as
\begin{equation}
\text{CF}_{\pm} = \frac{\Phi_{\texttt{Daemonflux}}\pm \Delta\Phi_{\texttt{Daemonflux}}}{\Phi_{\text{GSF+Sibyll 2.3c}}} \, ,
\label{eq:DeltaCF}
\end{equation}
where $\Delta\Phi_{\texttt{Daemonflux}}$ denotes the uncertainty on the flux predicted by the \texttt{Daemonflux} model.
The resulting variations in the CFs are then used to evaluate the systematic uncertainty relating to the flux, as described in Sect.~\ref{sec:EvtSel}.

\subsection{Tuning on \texttt{CORSIKA} weighted by \texttt{Daemonflux}}
\label{tuningsec}
The same tuning procedure as in Ref.~\cite{andreypaper} is followed, and the \texttt{CORSIKA} v7.741 simulations from the same study are also used as a starting point. The atmospheric muons from \texttt{CORSIKA} are propagated to seven depths ranging from $2\text{ to }3.5$~km below sea level in steps of 250 m, using the \texttt{PROPOSAL} v6.1.5 software~\cite{proposal}.  
The same energy loss processes and seawater composition accounted for in Ref.~\cite{andreypaper} are used.
The propagated atmospheric muons are re-weighted using the aforementioned CFs. The parametric formulae which describe the single muon flux in \texttt{MUPAGE} are fitted to the distributions at each depth. This parameterised single muon flux $\phi$, with multiplicity $m=1$, at depth $h$, and zenith angle $\theta$ is~\cite{mupage2}:
\begin{equation}
    \phi(m=1;h,\theta) = K_{0}(h) \cos\theta \,  \cdot e^{K_{1}(h) \cdot \sec \theta} \, ,
    \label{fluxfunc}
\end{equation}
with
\begin{equation}
    K_{0}(h) = K_{0a} \cdot h^{K_{0b}} \, ,
    \label{eqn2}
\end{equation}
and
\begin{equation}
    K_{1}(h) = K_{1a} \cdot h + K_{1b} \, .
    \label{eqn3}
\end{equation}
A fit to the \texttt{CORSIKA} data at each depth is performed using Eq.~\ref{fluxfunc} to obtain values of $K_0$ and $K_1$. The values of $K_{0a}$, $K_{0b}$, $K_{1a}$, and $K_{1b}$ are then determined by a separate fit to the new values of these parameters as a function of the depth.

\begin{figure}[!ht]
\centering
\includegraphics[width=0.72\textwidth]{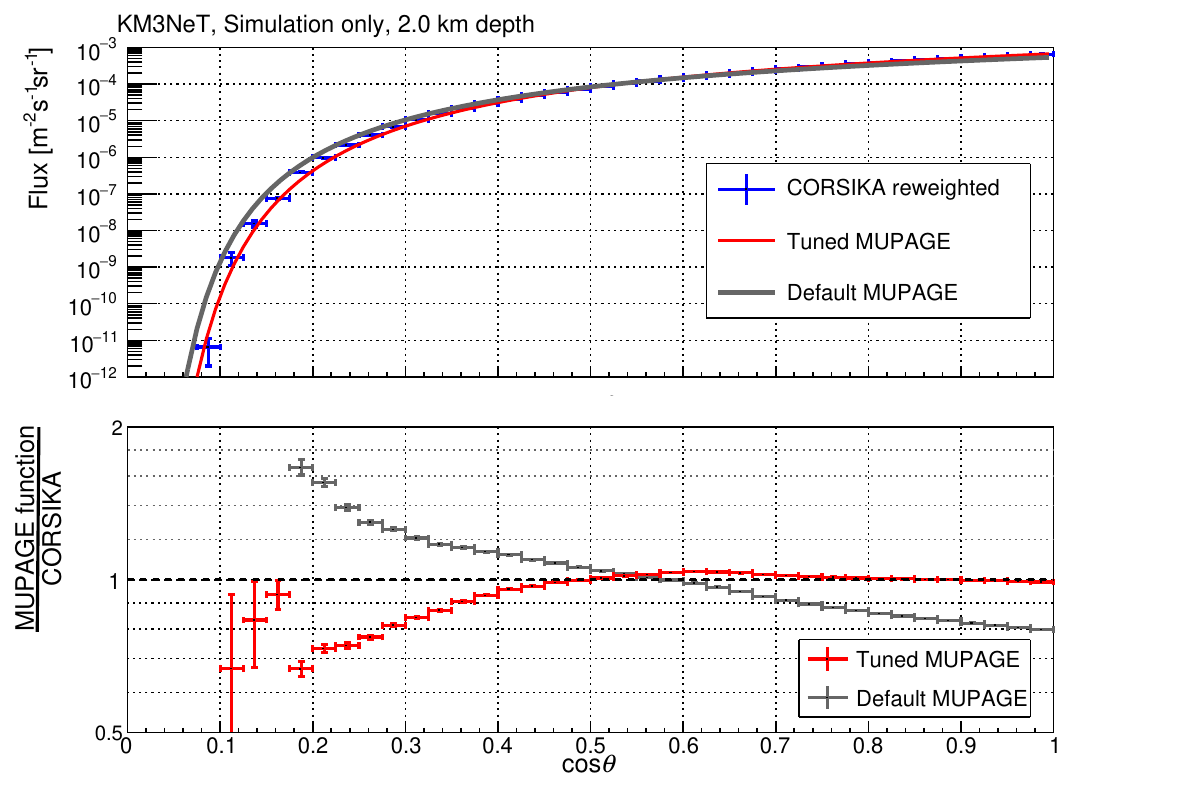}
\caption{\label{fig1} Top: The tuned \texttt{MUPAGE} single muon flux function (red), the default function (grey), and the \texttt{CORSIKA} events (blue) weighted by Correction Factors which encapsulate the \texttt{Daemonflux} model, are presented in terms of the flux as a function of the generated $\cos\theta$, at 2 km depth below sea level. Bottom: The ratio of the two \texttt{MUPAGE} parameterisations (with the default and tuned parameters) with respect to \texttt{CORSIKA} is shown. Note that the y-axes are shown in log-scale and that some points lie outside of the vertical axis ranges shown.}
\end{figure}

An example from the fitting procedure is shown in Fig.~\ref{fig1}, where Eq.~\ref{fluxfunc} is fitted to the re-weighted \texttt{CORSIKA} simulations at a depth of 2 km below sea level. 
The fitted function clearly reproduces the data for $\cos \theta \ge$ 0.4. For a conservative comparison, the depth at which the difference between the tuned function and the weighted \texttt{CORSIKA} data is largest is used here.

Using the default parameterisation to describe the single-muon energy spectrum, the predictions from \texttt{MUPAGE} agree with those from the re-weighted \texttt{CORSIKA} simulations within 10\% in the energy range 10 GeV -- 5 TeV. However, if the same fitting procedure is carried out using the re-weighted \texttt{CORSIKA} events, a 10\% agreement is found in a narrower energy range of 10 GeV -- 700 GeV. The default single muon energy parameterisation provides a better agreement in the entire energy range and hence, is left unchanged.

The parametric values pertaining to the multi-muon flux and the lateral spread are taken from the study of Ref.~\cite{andreypaper}, since that tuning procedure closely reproduces the multiplicity distributions from
\texttt{CORSIKA} (see e.g. Fig.~4 therein). The default and new values of the \texttt{MUPAGE} parameters are summarised in Table \ref{table1}. The rest of the parameters remain unchanged from their default values. 

\begin{table}[h!]
\centering
\begin{tabular}{ |c|c|c| } 
 \hline
 \multicolumn{3}{|c|}{From tuning to \texttt{CORSIKA} weighted by \texttt{Daemonflux}} \\
 \hline
 \texttt{MUPAGE} parameter & tuned value & default value \\
 \hline
 K0a & 0.01370 & 0.0072 \\
 \hline
 K0b & -2.0894 & -1.927 \\
 \hline
 K1a & -0.5930 & -0.581 \\
 \hline
 K1b & -0.2060 & 0.034 \\ 
 \hline
  \multicolumn{3}{|c|}{From tuning to \texttt{CORSIKA} - GSF+Sibyll2.3d} \\
  \hline
 ni0a & -0.0648 & -0.0771 \\
 \hline
 ni0b & 0.4328 & 0.524 \\
 \hline
 ni0c & 2.4748 & 2.068 \\
 \hline
 ni1a & 0.0427 & 0.03 \\ 
 \hline 
 ni1b & 0.4764 & 0.47 \\ 
 \hline
 RHO0a & -2.1256  & -1.786 \\
  \hline
 RHO0b & 	27.2228  & 28.26 \\
 \hline
 RHO1 & 	-1.025  & -1.06 \\ 
 \hline
 THETA0 & 	10.0  & 1.3 \\
 \hline
 ALPHA0a & 	-1.1038  & -0.448 \\
 \hline
 ALPHA0b & 	7.4929  & 4.969 \\
 \hline
 ALPHA1a & 	0.0794  & 0.0194 \\
 \hline
 ALPHA1b & 	0.0986  & 0.276 \\
 \hline
\end{tabular}
 \caption{List of tuned and default \texttt{MUPAGE} values, following the procedure described in the text. The other \texttt{MUPAGE} parameters have remained unchanged from their default value.}
 \label{table1}
\end{table}

\subsection{Validation}
\begin{figure}[!ht]
\centering
\includegraphics[width=0.47\textwidth]{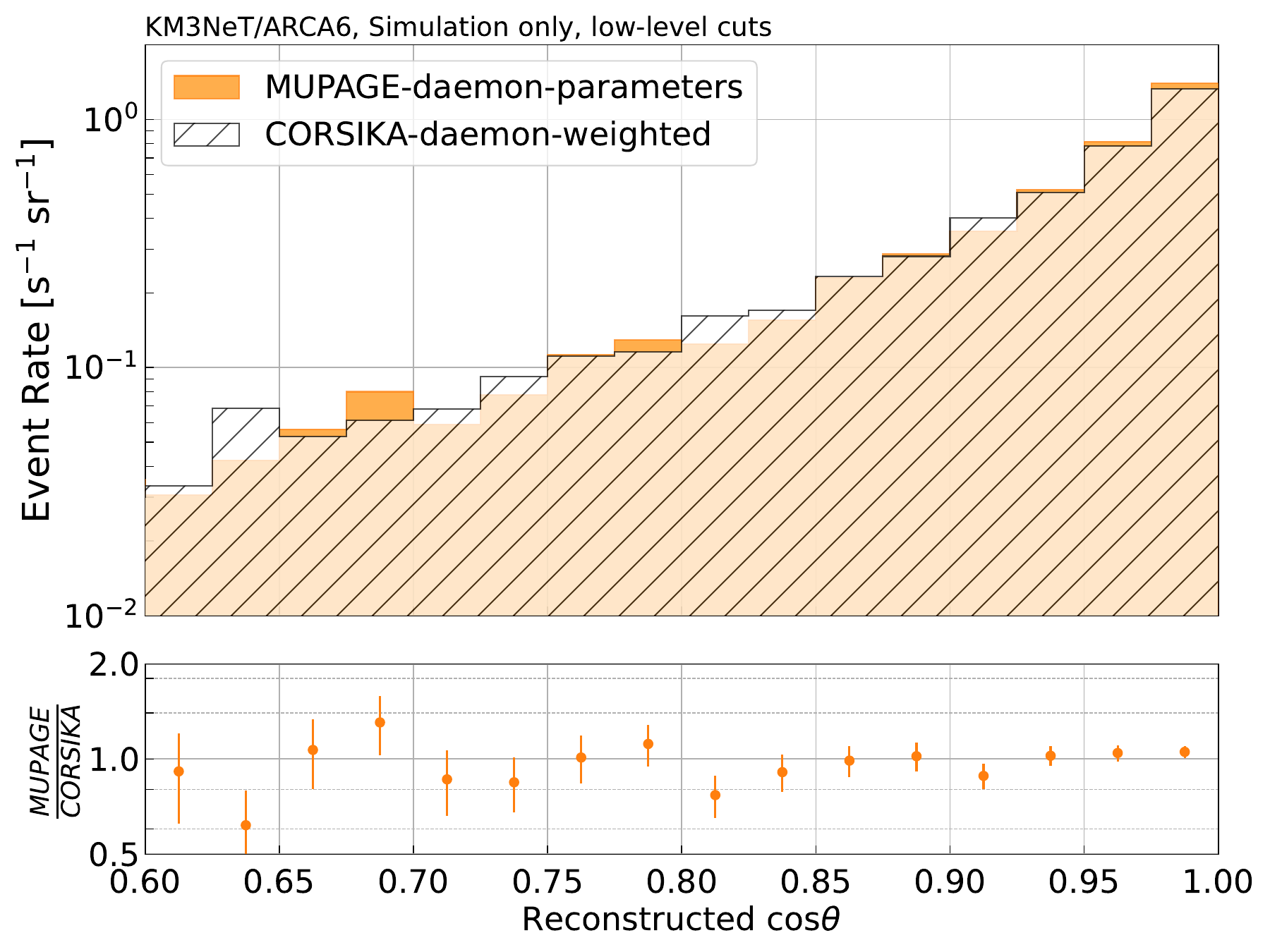}
\includegraphics[width=0.47\textwidth]{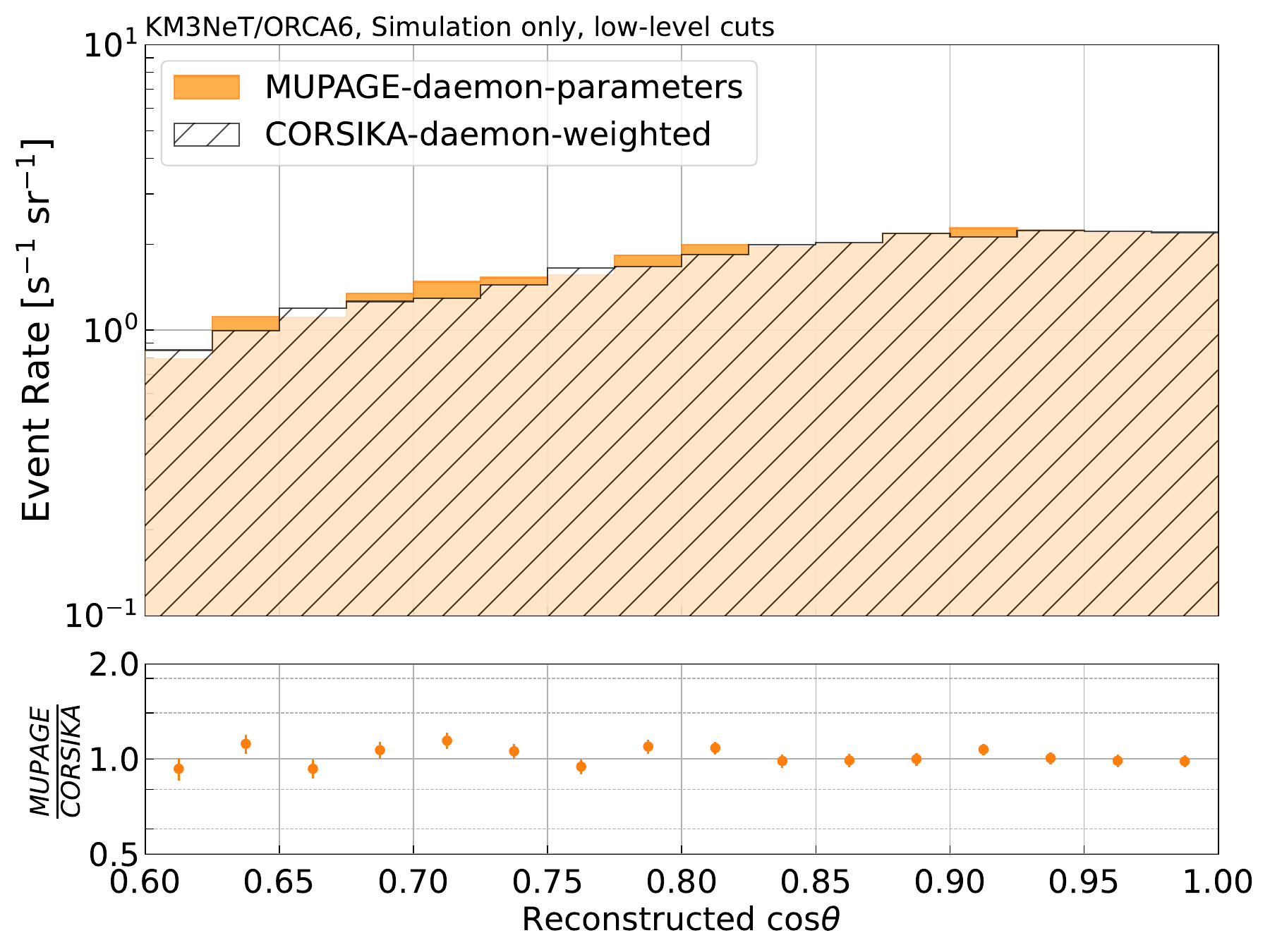}
\caption{\label{fig:costheta_mc_mc}The reconstructed $\cos\theta$ distributions obtained from the \texttt{Daemonflux}-based \texttt{CORSIKA} and \texttt{MUPAGE} simulations are compared, using the event rates in the detectors, as well as the ratio of the \texttt{MUPAGE} to the \texttt{CORSIKA} data. Top: ARCA6, bottom: ORCA6. Low-level event quality cuts which reject poorly reconstructed events and noise are included as described in the text.}
\end{figure}

\begin{figure}[!ht]
\centering
\includegraphics[width=0.47\textwidth]{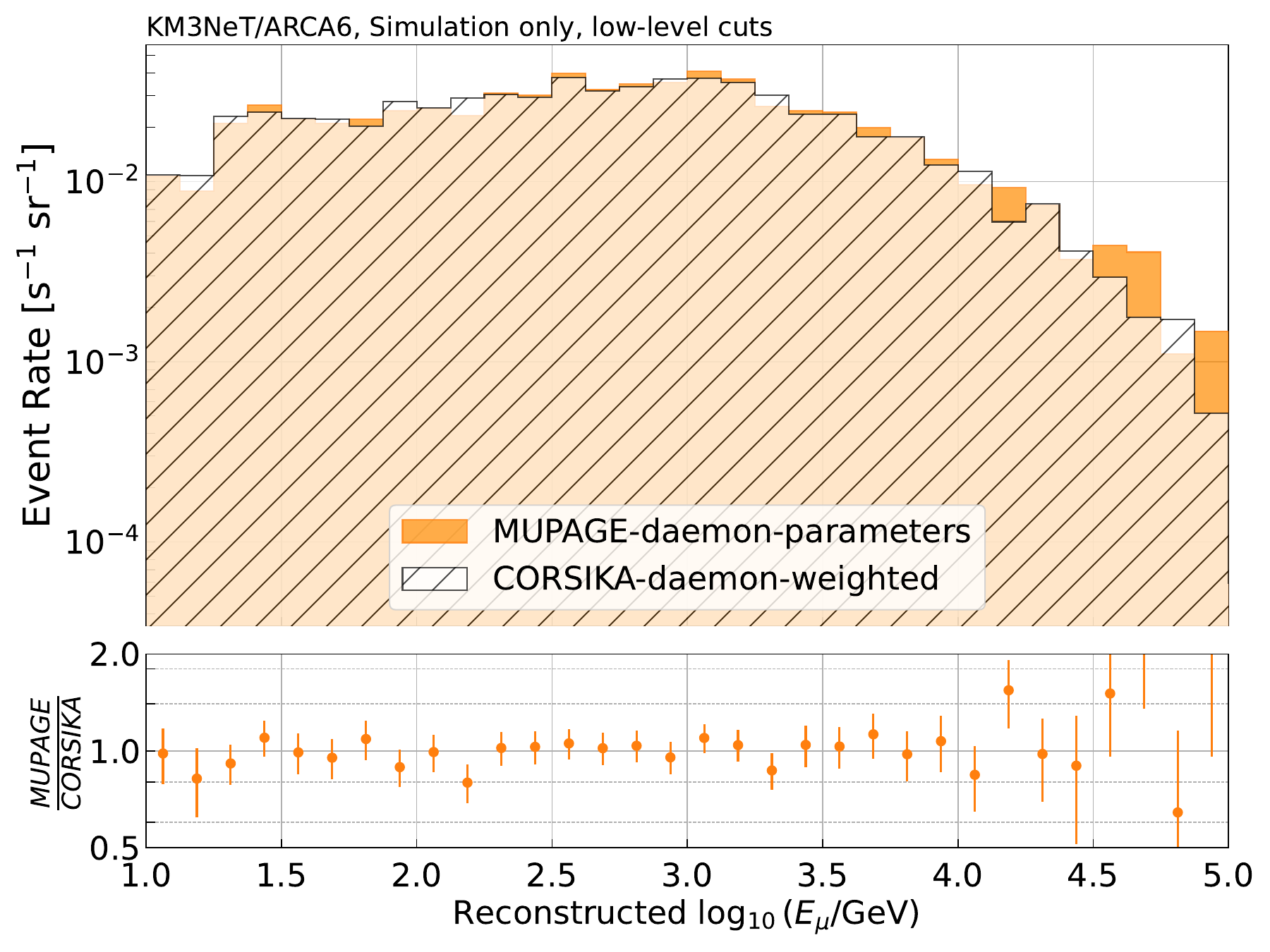}
\includegraphics[width=0.47\textwidth]{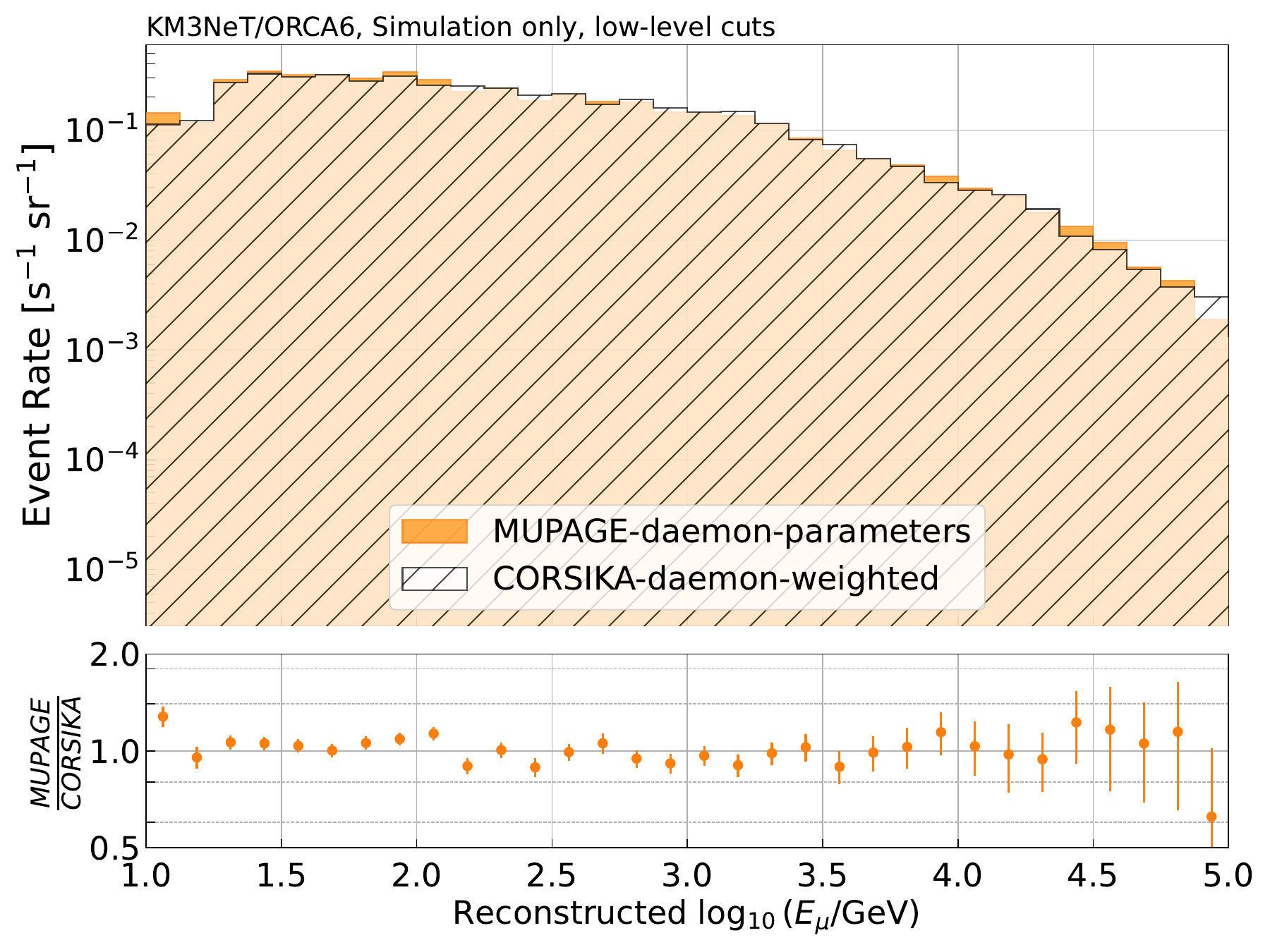}
\caption{\label{fig:energy_mc_mc}The reconstructed energy distributions obtained from the \texttt{Daemonflux}-based \texttt{CORSIKA} and \texttt{MUPAGE} simulations are compared, using the event rates in the detectors, as well as the ratio of the \texttt{MUPAGE} to the \texttt{CORSIKA} data. Top: ARCA6, bottom: ORCA6. Low-level event quality cuts which remove poorly reconstructed events and noise are included as described in the text.}
\end{figure}

The \texttt{CORSIKA} simulations used in Sect.~\ref{tuningsec} are available only for the ARCA6 and ORCA6 detectors. In order to reduce noise from bioluminescence and $^{40}$K decays, and remove poorly-reconstructed events, an event selection is applied, further described in Sect.~\ref{tab:EvtSel}. The selected event rate as a function of the reconstructed $\cos\theta$ using \texttt{CORSIKA} and \texttt{MUPAGE} --- both modified according to the \texttt{Daemonflux}-based procedure described above --- and their ratio are presented in Fig.~\ref{fig:costheta_mc_mc}, for single muons only. The equivalent distributions for the reconstructed energy are shown in Fig.~\ref{fig:energy_mc_mc}. The \texttt{CORSIKA} and \texttt{MUPAGE} distributions, utilising the \texttt{Daemonflux} model, are in agreement within statistical errors.

\section{Event Selection and Evaluation of Systematic Uncertainties}
\label{sec:EvtSel}

The comparison of the updated atmospheric muon simulation to data is carried out for 10 data runs from ARCA21 and ORCA13. These data runs are selected from each detector which pass quality standards such as $> 99\%$ detector uptime and are well-calibrated, as according to the standard run selection procedure. The simulations take into account the particular data-taking conditions of each of these runs in a `run-by-run' approach. For the ORCA detector, the absorption length of light in seawater is set to 0.9 of its nominal value, following from the recent work of Ref.~\cite{waterproperties}.  

\subsection{Event selection}
Two different event selections are used to validate the robustness of the data/MC agreement:
\begin{itemize}
    \item \textit{low-level} cuts to reduce noise due to bioluminescence and $^{40}$K decays;
    \item \textit{high-level} cuts to reject mis-reconstructed muons in addition to the noise.
\end{itemize}
In the low-level event selection, the number of hits used in the reconstruction of the muon ($N_\textbf{hits}$) is required to be greater than 20 and the logarithm of the likelihood of reconstruction ($\ln\mathcal{L}$), which determines the fit quality, is required to be greater than 50. 
In previous comparisons~\cite{andreypaper} between atmospheric muon data and simulations in the KM3NeT experiment using only the low-level event selection, the reconstructed $\cos\theta$ was required to be greater than 0.6 (0.5) for ARCA6 (ORCA6). This is due to the fact that prevailing mis-reconstructed vertical muons dominate over true horizontal muons outside this range, if only the low-level cuts are applied. For ARCA, only the muon tracks with reconstructed energies greater than 100 GeV are considered since the detector size and geometry result in a reduced reconstruction quality at lower energies. In ORCA, the muon candidates are required to have a reconstructed energy greater than 5~GeV to remove events in which noise significantly compromises the reconstruction. Furthermore, at energies below 5~GeV, the \texttt{Daemonflux} model does not take into account geomagnetic effects on the atmospheric lepton fluxes.  

In order to assess the data-MC agreement relevant to higher level analyses in the KM3NeT experiment and to assess the agreement in a wider range of atmospheric muon zenith angle, a set of more stringent cuts are derived. The reconstructed muon track length $\ell_{\mathrm{track}}$, and the error on the reconstructed track direction in the detector $\beta_{0}$, are often among the variables used to select well-reconstructed events suitable for high-level analyses. Scanning over thresholds of $\ell_{\mathrm{track}}$ and $ \beta_{0}$, the parameter space resulting in the best reconstruction of true zenith angles is chosen such that the statistics is sufficient for a data-MC comparison. The sets of cuts resulting from the scan are summarised in Tab.~\ref{tab:EvtSel}.

\begin{table}[ht]
\centering
\begin{tabular}{lcc}
\hline
Selection variable & ARCA21 & ORCA13 \\
\hline
\multicolumn{3}{ c }{Low-level selection}\\ \hline
Reconstructed energy, $E_{\mathrm{rec}}$ & $> 100~\mathrm{GeV}$ & $> 5~\mathrm{GeV}$ \\
Zenith angle, $\cos\theta$ & $> 0.3$ & $> 0.3$ \\
Number of hits, $N_{\mathrm{hits}}$ & $> 20$ & $> 20$ \\
Fit quality, $\ln\mathcal{L}$ & $> 50$ & $> 50$ \\ \hline
\multicolumn{3}{ c }{Additional variables for high-level selection}\\ \hline
Track length, $\ell_{\mathrm{track}}$ & $> 95.7$\,m & $> 95.7$\,m \\
Track quality, $\log_{10}(\beta_0[^\circ])$ & $< -1.91$ & $< -1.48$ \\
\hline
\end{tabular}
\caption{Event selection criteria for the ARCA21 and  ORCA13 detectors.}
\label{tab:EvtSel}
\end{table}

\begin{figure}[h!]
    \centering
    \includegraphics[width=0.59\linewidth]{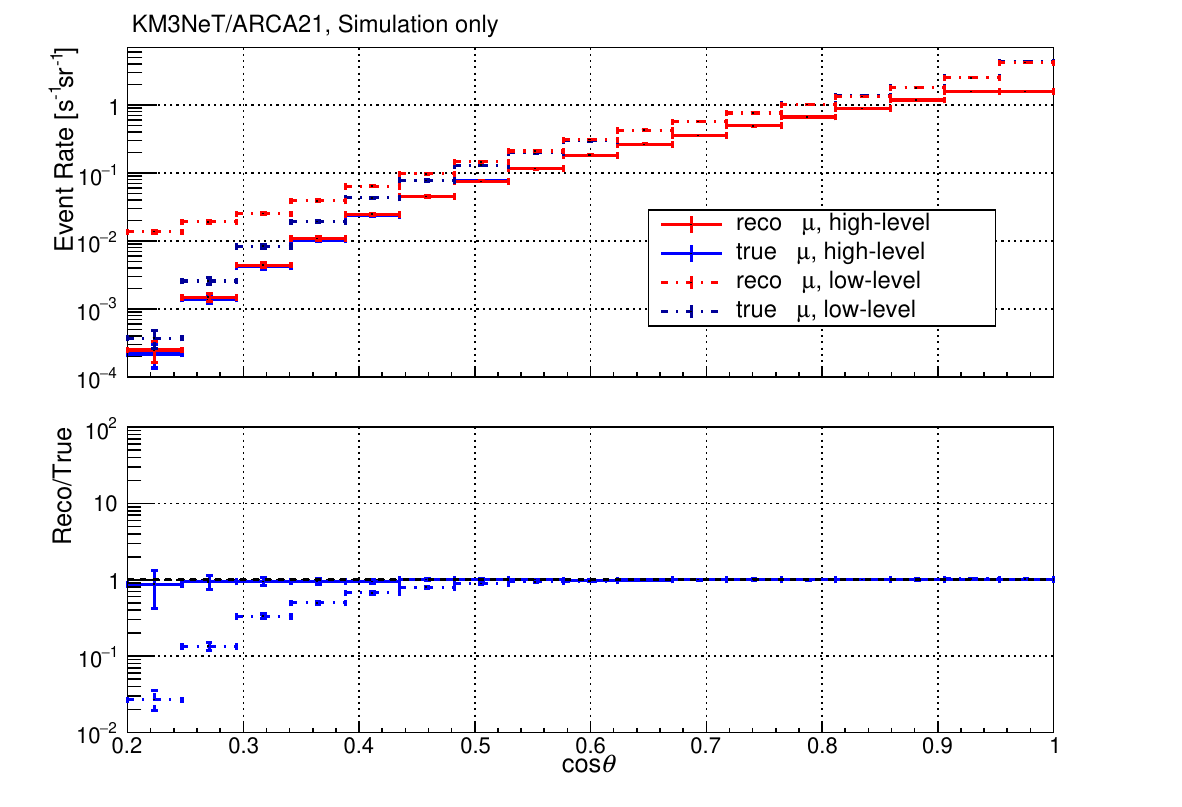}
    \includegraphics[width=0.59\linewidth]{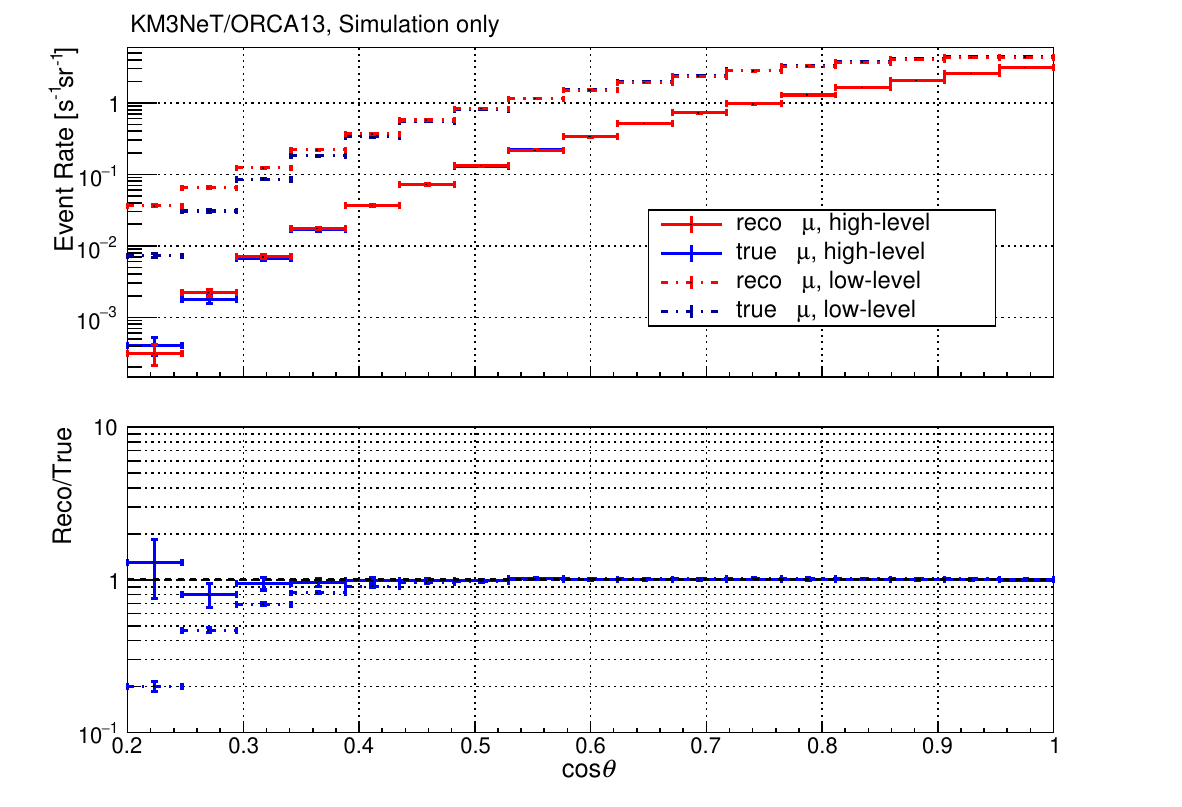}
    \caption{The simulated atmospheric muon rates in ARCA21 (top) and ORCA13 (bottom) are shown as a function of reconstructed $\cos\theta$. The true and reconstructed simulated muon rates and their ratios for the high-level (solid lines) and low-level (dashed lines) event selections are shown.}
    \label{fig:truereco}
\end{figure}

The resulting comparison between the true and reconstructed $\cos\theta$ for the low-level and high-level event selections, for both detectors and using only MC simulations, is shown in Fig.~\ref{fig:truereco}. For the low-level selection, the true and reconstructed muon directions are in agreement down to $\cos\theta=0.6$. The high-level event selection maintains sufficient statistics for a meaningful comparison and shows improved agreement down to $\cos\theta=0.3$. For the remainder of this article, the high-level event selection is used.
 
\subsection{Systematic Uncertainties}
The theoretical and experimental systematic uncertainties on the reconstructed muon rate are evaluated for the ARCA21 and ORCA13 detectors.
The main sources of systematic uncertainties considered for the simulation of atmospheric muons are:
\begin{itemize}
    \item[1.] the absorption length of light in seawater ($\lambda_{\text{abs}}$) ;
    \item[2.] the light detection efficiency ($\epsilon_{\text{PMT}}$);
    \item[3.] the data-driven uncertainty from the  \texttt{Daemonflux} model;
    \item[4.] the \texttt{MUPAGE} tuning procedure itself.
\end{itemize}
Both $\lambda_{\text{abs}}$ as well as $\epsilon_{\text{PMT}}$ are known to a precision of about 10\%~\cite{andreypaper}. The systematic uncertainties on these respective quantities as a function of  reconstructed $\cos\theta$ are obtained by varying their nominal value by $\pm10\%$, and by fitting the resulting upward ($+10\%$) and downward ($-10\%$) ratios with respect to the nominal muon rate. These are defined as
\begin{equation}
    \Delta \text{Rate}_{\pm \text{ rel}} = \frac{\text{Rate} (\text{nominal } \, \lambda_{\text{abs}},\epsilon_{\text{PMT}} \pm 10\%)}{\text{Rate} (\text{nominal } \, \lambda_{\text{abs}},\epsilon_{\text{PMT}})} \, .
    \label{eq:sys}
\end{equation}
In order to estimate the uncertainties on muon rates as a function of reconstructed energy, envelopes built from these ratios, also using the $\pm10\%$ variations as for the $\cos\theta$ case, are used as uncertainties and no further fits are performed.  

In order to evaluate the uncertainty related to  \texttt{Daemonflux}, the can-level energies of the muon bundles are back-propagated to sea level using the method described in Ref.~\cite{Bugaev}. The upward and downward variations of the CFs at these back-propagated energies are then evaluated according to Eq.~\ref{eq:DeltaCF} together with a nominal CF using Eq.~\ref{eq:CF}, and their ratio is used for each event $i$ as an additional weight $w^\pm_{i}$: 
\begin{equation}
    w^\pm_{i} = \frac{\text{CF}_{\pm}^{\text{E(sea)}}}{\text{CF}^{\text{E(sea)}}}.
    \label{eq:daemonuncert}
\end{equation}

The ratios between the nominal and the systematically-varied event rates are used as uncertainties on the flux. It is found that these uncertainties agree with those obtained from the true sea-level muon energy (obtained from \texttt{CORSIKA} simulations) within 2\%.

The uncertainty due to the \texttt{MUPAGE} tuning itself is obtained from Fig.~\ref{fig1}, using the ratio of the flux as a function of $\cos\theta$ for the tuned \texttt{MUPAGE} function and the \texttt{Daemonflux}-weighted \texttt{CORSIKA} simulations. The large differences between the true and reconstructed energies over the entire energy range prevent a reliable estimation of the tuning uncertainty as a function of the energy. As a result, for the reconstructed energy, a tuning uncertainty is not included.
The scattering length of light in seawater is not considered in this study, since it is not expected to significantly affect the rate of events in the detectors~\cite{andreypaper}.

The ranges of the relative uncertainties on the muon rates as a function of $\cos\theta$ and the energy of the muon bundle related to the aforementioned quantities are summarised in Tab. \ref{tab:uncertainties}.

\begin{table}[htbp]
\centering

\begin{tabular}{lccc}
\hline
Detector & Source & $\cos\theta$ (\%) & $E_{\mu}$ (\%) \\
\hline
ARCA21 & $\lambda_{\text{abs}}$  &  21--30 & 3--60 \\
     & $\epsilon_{\text{PMT}}$     &  20--26 & 4--60  \\
     & \texttt{Daemonflux}  &  4--15 & 2--20 \\
     & Tuning  & 2--20 & -- \\
\hline
ORCA13 & $\lambda_{\text{abs}}$  &  5--23 &  1--41 \\
     & $\epsilon_{\text{PMT}}$     &  4--14 &  2--53 \\
     & \texttt{Daemonflux}  &  2--12 & 2--12 \\
     & Tuning & 2--20 & --\\
\hline
\end{tabular}
\caption{Range of relative uncertainties on muon rates as a function of $\cos \theta$ and $E_{\mu}$ for ARCA21 and ORCA13.}
\label{tab:uncertainties}
\end{table}

The dominant sources of systematic uncertainty for ARCA21 are from $\lambda_{\text{abs}}$ and $\epsilon_{\text{PMT}}$. The \texttt{Daemonflux} uncertainties are significantly lower than the detector uncertainties. In the case of ORCA13, for the uncertainties as a function of $\cos\theta$, the experimental uncertainties ($\lambda_{\text{abs}}$ and $\epsilon_{\text{PMT}}$) are comparable to the \texttt{Daemonflux} uncertainties. It should be noted that the detector uncertainties for ARCA21 are significantly larger than those for ORCA13. 

\section{Data-MC Comparison}
\label{sec:datamc}
The comparisons between the new atmospheric muon simulation and data from the ORCA13 and ARCA21 detectors are shown in Fig.~\ref{fig:datamc_zen} and~\ref{fig:datamc_E}. The event rates in the detectors are compared as a function of the reconstructed $\cos\theta$ and the reconstructed energy of the muon bundle $E_{\mu}$, both obtained from the track reconstruction procedure. The systematic uncertainties corresponding to the $\lambda_{\text{abs}}$, and the $\epsilon_{\text{PMT}}$ , described in Sec.~\ref{sec:EvtSel}, are summed up in quadrature and denoted as detector uncertainties. The flux and tuning uncertainties are further added in quadrature with the detector uncertainties.

\subsection{Comparisons as a function of $\cos\theta$}
\begin{figure}[h!]
    \centering
    \includegraphics[width=0.495\linewidth]{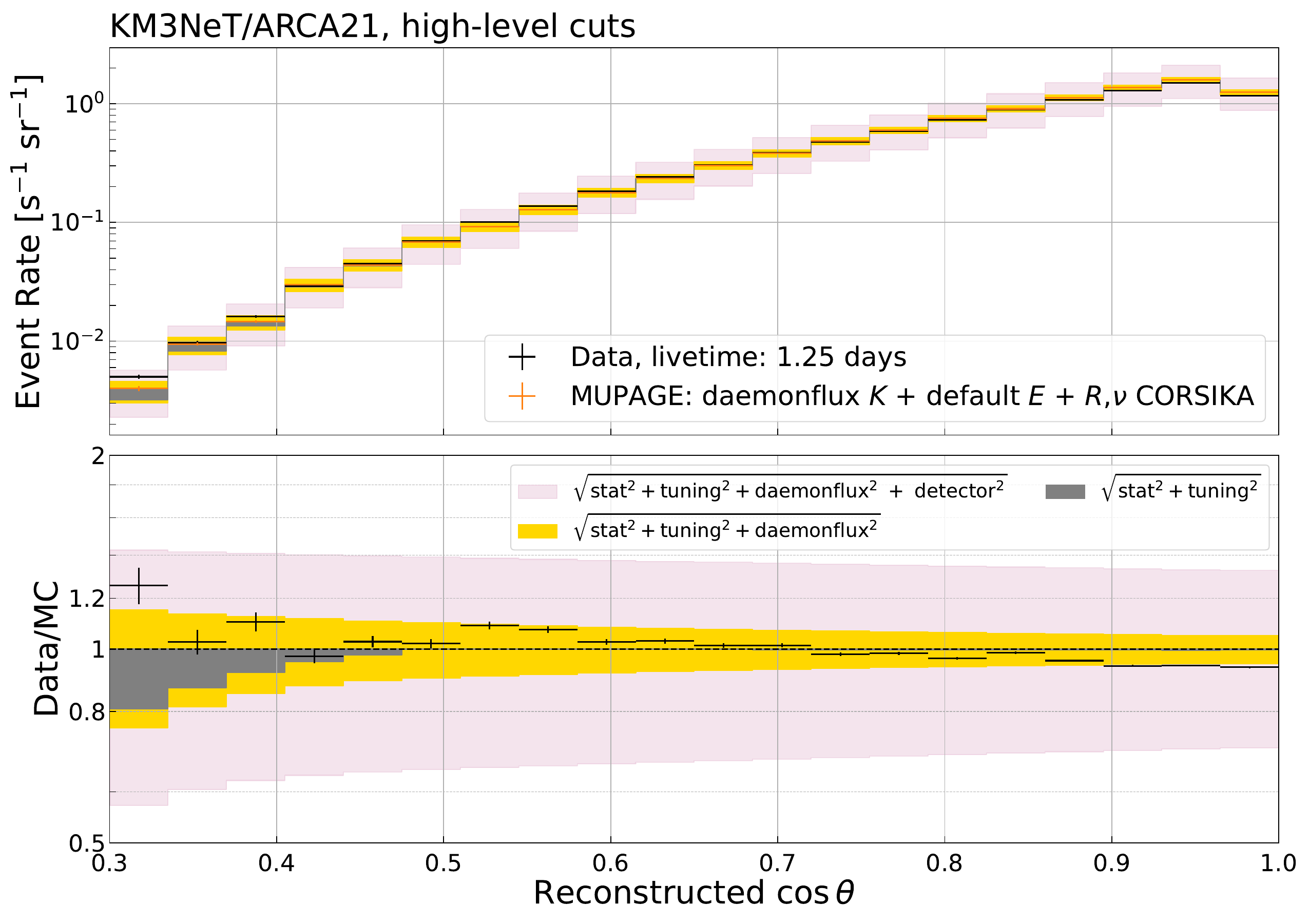}
    \includegraphics[width=0.495\linewidth]{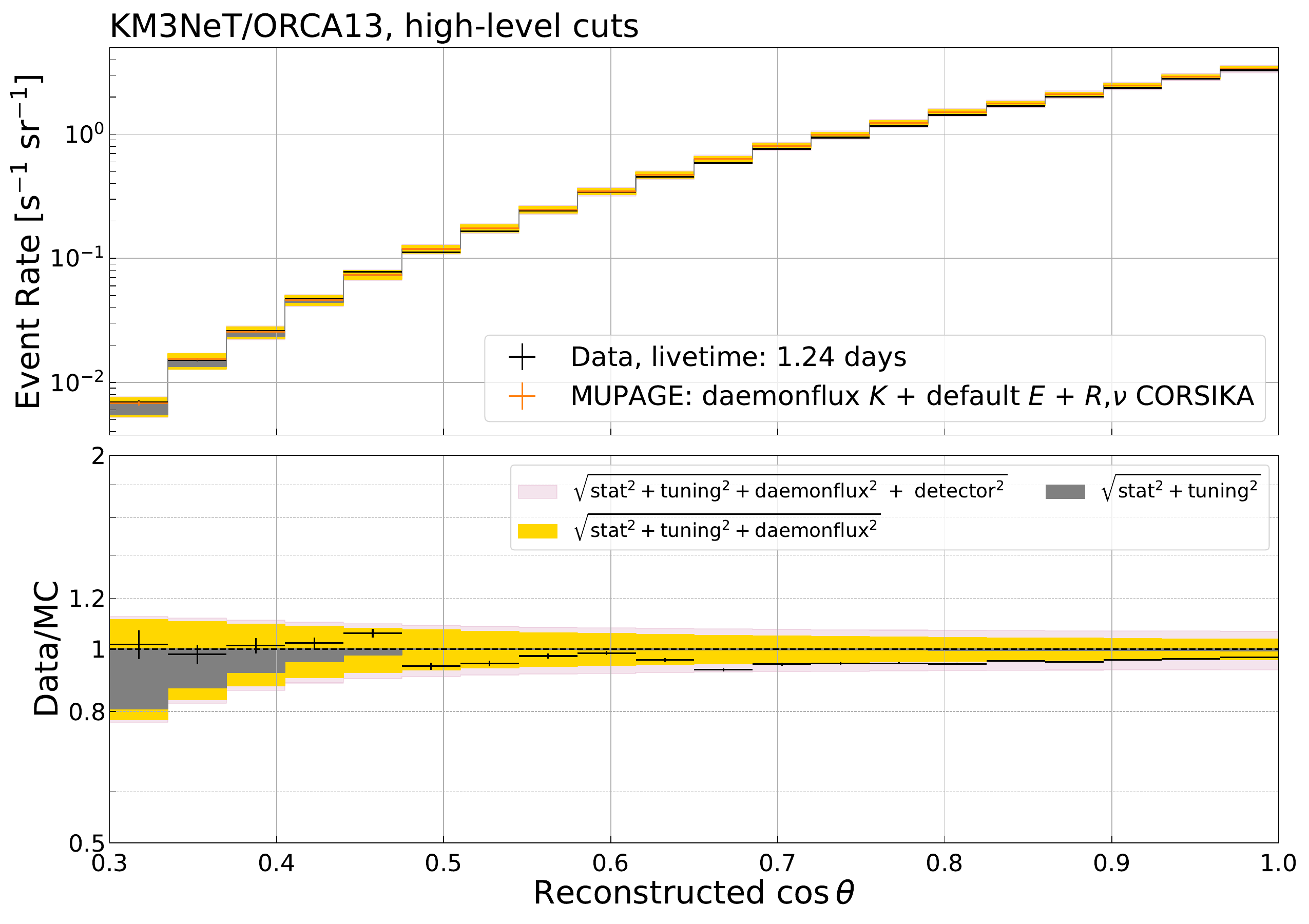}
    \caption{The event rate for reconstructed muon tracks in the ARCA21 (left) and ORCA13 (right) detectors for data and atmospheric muons simulated according to the new \texttt{MUPAGE} parameterisation using the high-level event selection, and the corresponding ratio, are shown as a function of reconstructed $\cos\theta$. The systematic uncertainties associated with these event rates are also shown. The event selection and systematic uncertainties are discussed in the text.}
    \label{fig:datamc_zen}
\end{figure}

The event rates shown in Fig.~\ref{fig:datamc_zen} for the ARCA21 and ORCA13 detectors cover a wider range of reconstructed $\cos\theta$ compared to Ref.~\cite{andreypaper}, thanks
to the high-level cut selection which suppresses the contribution from poorly reconstructed muons at lower values of $\cos\theta$. 

The effects of the systematic uncertainties described in Tab.~\ref{tab:uncertainties} are also included in Fig.~\ref{fig:datamc_zen}. On average (at $\cos\theta \approx 0.8$), the data-MC ratio is found to be 1.01 (0.95) for ARCA21 and 0.96 (0.95) for ORCA13 while using the high-level event
selection. Using the low-level selection, the corresponding ratio is 0.98 (0.98) for ARCA21 and
0.93 (0.95) for ORCA13. Employing the new MUPAGE parameterisation results in a remarkable improvement, as previous comparisons applying the low-level selection showed a discrepancy between data and simulation at a level of about 40\% and 60\% for ORCA and ARCA respectively. 

\subsection{Comparisons as a function of $E_{\mu}$}
\begin{figure}[h!]
    \centering
    \includegraphics[width=0.495\linewidth]{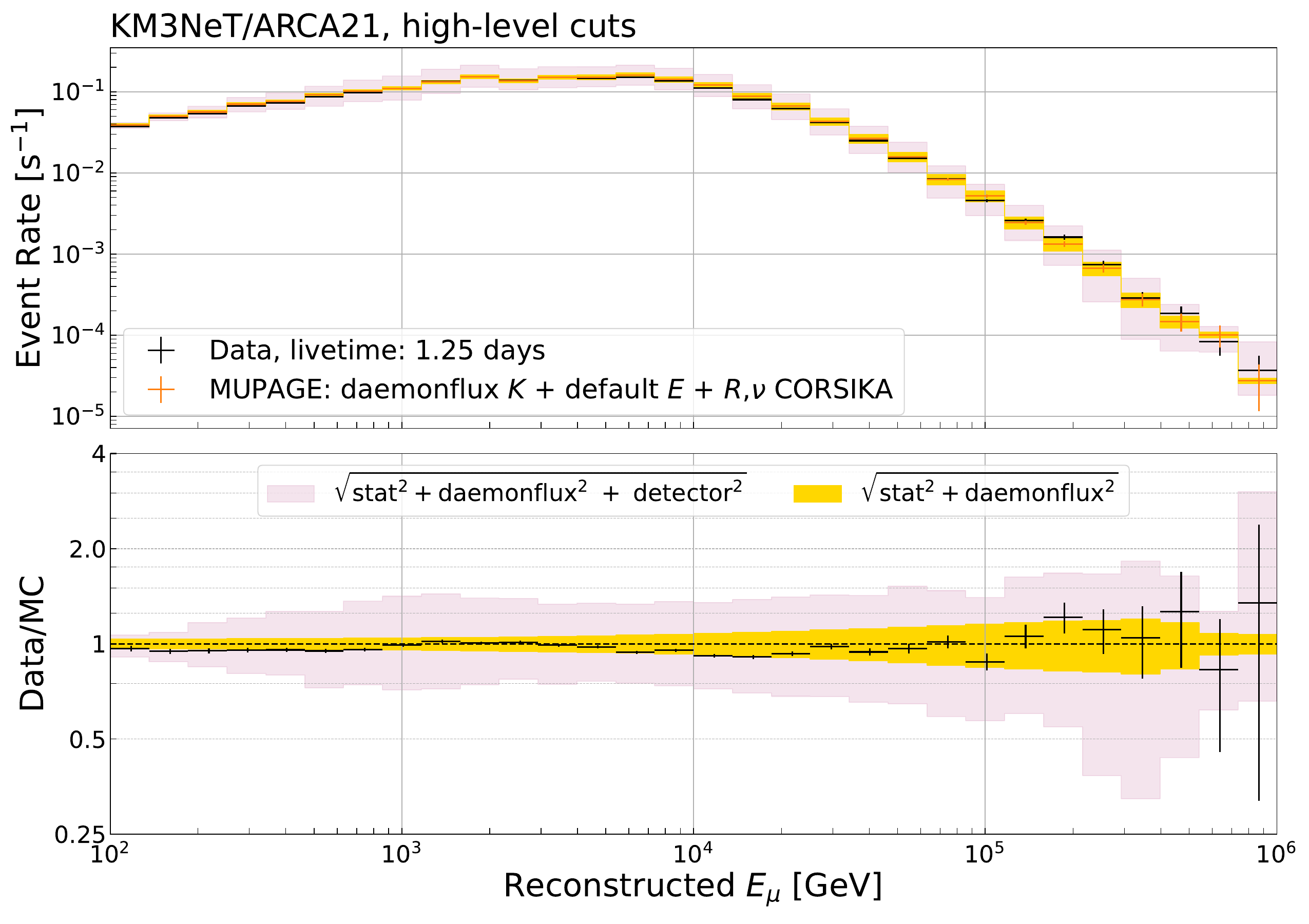}
    \includegraphics[width=0.495\linewidth]{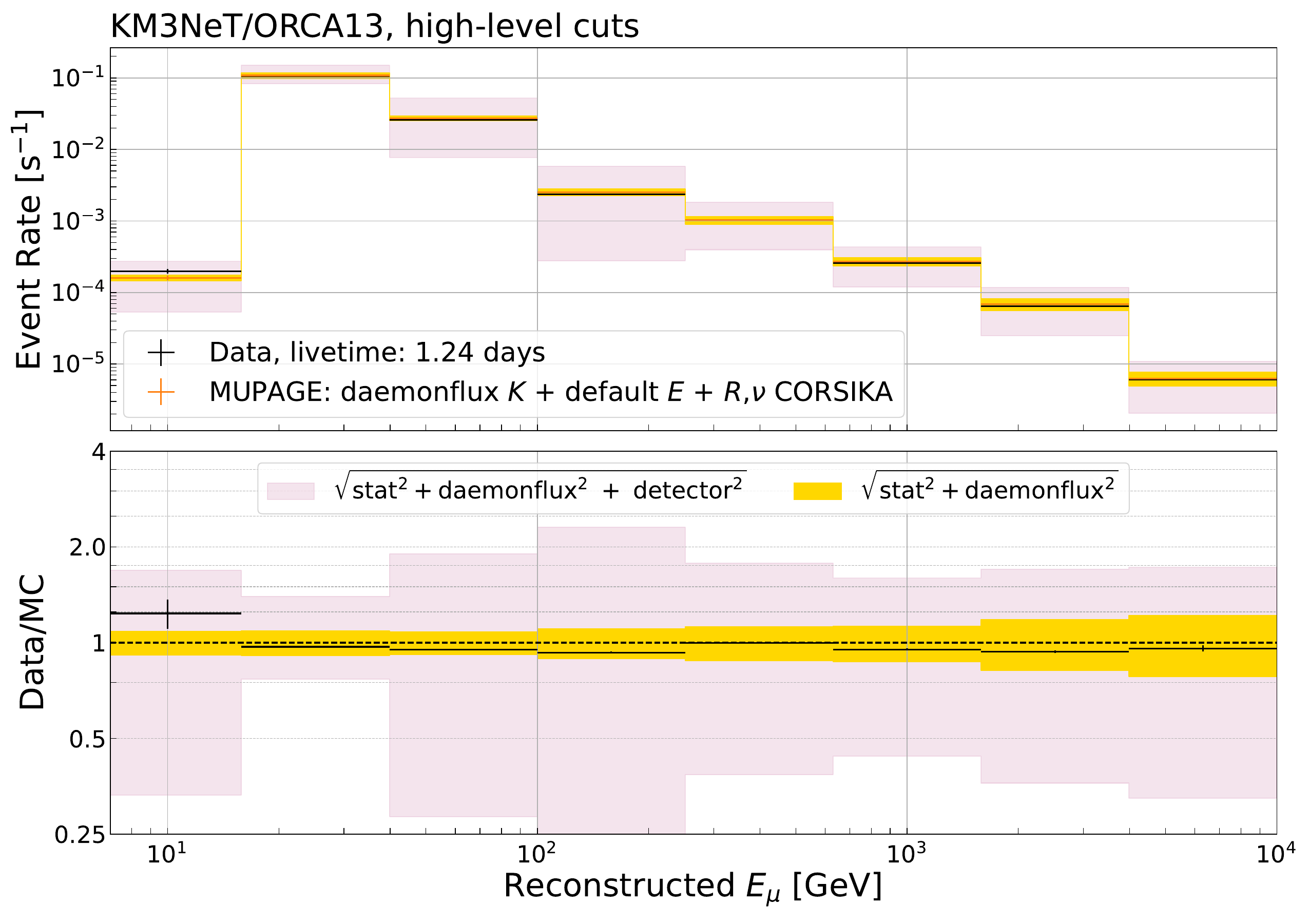}
    \caption{The event rate for reconstructed muon tracks in the ARCA21 (left) and ORCA13 (right) detectors for data and atmospheric muons simulated according to the new \texttt{MUPAGE} parameterisation using the high-level event selection, and the corresponding ratio, are shown as a function of reconstructed energy. The systematic uncertainties associated with these event rates are also shown. The event selection and systematic uncertainties are discussed in the text.}
    \label{fig:datamc_E}
\end{figure}

The event rates for data and MC as a function of energy are shown in Fig.~\ref{fig:datamc_E} for the ARCA21 and ORCA13 detectors. The lower end of the range used for these comparisons is determined by the quality of reconstruction of atmospheric muons in each detector. On the other hand, the higher end of the range shown is determined by the availability of statistics.

The systematic uncertainties described in Tab.~\ref{tab:uncertainties} are also included in Fig.~\ref{fig:datamc_E}. On average (at $E_{\mu} \approx 10^{3}$ GeV), the data-MC ratio is found to be 1.00 (0.98) for ARCA21 and 0.95 (1.03) for ORCA13 while using the low-level event selection, and 0.98 (0.99) for ARCA21 and 0.98 (0.95) for ORCA13 while using the high-level event selection. The level of agreement of the muon rates as a function of energy is similar to that as a function of $\cos\theta$.

\section{Conclusions}
\label{sec:conclusion}
The discrepancies between data and theoretical predictions observed in the experiments studying extensive air showers is known as the Muon Puzzle. Two key ingredients to understand the Muon Puzzle are the primary flux and mass composition of cosmic rays, and their hadronic interactions with the Earth's atmosphere. Similar discrepancies were recently observed in the KM3NeT experiment, despite employing the state-of-the-art, data-driven cosmic ray flux provided by the Global Spline Fit model. This may suggest that the lack of knowledge of the hadronic interactions, especially at high pseudorapidities, contributes to the Muon Puzzle. 

To circumvent this lack of understanding, a data-driven model, \texttt{Daemonflux}, was developed to describe both the primary flux and mass composition of the cosmic rays, and their hadronic interactions with the Earth's atmosphere. Implementation of the \texttt{Daemonflux} model in the simulation chain in the KM3NeT experiment was performed via a new parameterisation of \texttt{MUPAGE}, the fast underwater muon flux generator. Detailed \texttt{CORSIKA} simulations of atmospheric muons have been used together with Correction Factors obtained via \texttt{MCEq} in order to incorporate the \texttt{Daemonflux} model as event weights. \texttt{MUPAGE} has then been tuned on the weighted \texttt{CORSIKA} simulations, thus allowing for a comparison of the \texttt{Daemonflux} model with data collected with the KM3NeT detectors. 

The new \texttt{MUPAGE} parameterisation derived in this study is shown to bring about a remarkable improvement in the description of KM3NeT data by the atmospheric muon simulation, reducing the corresponding differences to less than 5\% on average as a function of the reconstructed $\cos\theta$, as well as for the reconstructed energy. \texttt{Daemonflux} also provides uncertainties which are greatly reduced compared to the initial cosmic ray flux and hadronic interaction uncertainties as estimated in Ref.~\cite{andreypaper}. In this work, the approach to propagate these uncertainties and apply them to KM3NeT simulations is explored, and the comparison with data shows that the measured muon rates are compatible with the model --~within calculated uncertainties --- independently of the event selection. Furthermore, since the parameters of MUPAGE were tuned on generator-level CORSIKA events at different depths, the simulations show a good agreement with KM3NeT data irrespective of the detector depth and configuration. This result should provide a solid platform for detector behaviour studies and data quality selection, and significantly reduce systematic uncertainties for the main physics goals of KM3NeT, namely, measuring the neutrino mass ordering with ORCA and neutrino astronomy studies with ARCA.

It should be noted that different experiments probe a different phase space in the primary cosmic ray energy as well as the energy of the muons detected. Air shower detectors typically measure $\mathcal{O}$(GeV) muons originating from CRs with energies above 1 PeV, where indirect CR energy reconstruction depends on the hadronic interaction models used. Muons detected by the KM3NeT telescopes have energies at the TeV scale resulting from cosmic rays with energies ranging from 10 -- 100 TeV, thus, mostly measured with direct measurements. The agreement between data and \texttt{Daemonflux} shown in this article allows for this model to act as a benchmark that can be used to test any other model in the phase space relevant for KM3NeT cosmic ray measurements. Finally, this comparison serves to narrow down the phase space wherein the hadronic interaction models lack precision, thus taking the field of cosmic-ray physics one step closer to solving the problem of the muon deficit in theoretical predictions.

\section{Acknowledgements}
The authors acknowledge the financial support of:
KM3NeT-INFRADEV2 project, funded by the European Union Horizon Europe Research and Innovation Programme under grant agreement No 101079679; Funds for Scientific Research (FRS-FNRS), Francqui foundation, BAEF foundation. Czech Science Foundation (GAČR 24-12702S);
Agence Nationale de la Recherche (contract ANR-15-CE31-0020), Centre National de la Recherche Scientifique (CNRS), Commission Europ\'eenne (FEDER fund and Marie Curie Program), LabEx UnivEarthS (ANR-10-LABX-0023 and ANR-18-IDEX-0001), Paris \^Ile-de-France Region, Normandy Region (Alpha, Blue-waves and Neptune), France, The Provence-Alpes-Côte d'Azur Delegation for Research and Innovation (DRARI), the Provence-Alpes-Côte d'Azur region, the Bouches-du-Rhône Departmental Council, the Metropolis of Aix-Marseille Provence and the City of Marseille through the CPER 2021-2027 NEUMED project, The CNRS Institut National de Physique Nucléaire et de Physique des Particules (IN2P3), The ACME project funded by the European Union’s Horizon Europe Research and innovation programme under Grant Agreement No 101131928; ERC MuSES project No 101142396); ERC starting grant MessMapp, under contract No. 949555. The General Secretariat of Research and Innovation (GSRI), Greece; Istituto Nazionale di Fisica Nucleare (INFN) and Ministero dell’Universit{\`a} e della Ricerca (MUR). KM3NeT4RR MUR Project National Recovery and Resilience Plan (NRRP), Mission 4 Component 2 Investment 3.1, Funded by the European Union – NextGenerationEU,CUP I57G21000040001, Concession Decree MUR No. n. Prot. 123 del 21/06/2022; Ministry of Higher Education, Scientific Research and Innovation, Morocco, and the Arab Fund for Economic and Social Development, Kuwait;
Nederlandse organisatie voor Wetenschappelijk Onderzoek (NWO), the Netherlands; The grant “AstroCeNT: Particle Astrophysics Science and Technology Centre”, carried out within the International Research Agendas programme of the Foundation for Polish Science financed by the European Union under the European Regional Development Fund; The program: “Excellence initiative-research university” for the AGH University in Krakow; The ARTIQ project: UMO-2021/01/2/ST6/00004 and ARTIQ/0004/2021; Ministry of Education and Scientific Research, Romania; Slovak Research and Development Agency under Contract No. APVV-22-0413; Ministry of Education, Research, Development and Youth of the Slovak Republic; MICIU for PID2024-156285NB-C41, -C42- C43, funded by MICIU/AEI/10.13039/501100011033 and by FEDER, EU, and for CNS2023-144099; Generalitat Valenciana for CIDEGENT/2020/049, CIDEGENT/2021/23, CIDEIG/2023/20, CIPROM/2023/51 and INNVA1/2024/110 (IVACE+i), and Fundaci\'{o}n Bancaria La Caixa (ID 100010434), for LCF/BQ/PI25/12100025, Spain; Khalifa University internal grants (ESIG-2023-008, RIG-2023-070 and RIG-2024-047), United Arab Emirates; The European Union's Horizon 2020 Research and Innovation Programme (ChETEC-INFRA - Project no. 101008324). Views and opinions expressed are those of the author(s) only and do not necessarily reflect those of the European Union or the European Research Council. Neither the European Union nor the granting authority can be held responsible for them.

\end{document}